\documentclass[aps,prb,twocolumn,superscriptaddress,floatfix,longbibliography]{revtex4-2}
\usepackage{amsmath,amssymb,dsfont}
\usepackage{graphicx}
\usepackage{xcolor}
\usepackage{placeins}
\usepackage{bm}
\usepackage[colorlinks=true,linkcolor=teal,citecolor=teal,urlcolor=teal]{hyperref}

\newcommand{\Be}{{\bm{b}}}
\newcommand{\nord}[1]{{:}#1{:}}
\newcommand{\Rq}{\mathbf{q}}
\newcommand{\Rk}{\mathbf{k}}
\newcommand{\Rr}{\mathbf{r}}
\newcommand{\Q}{\mathbf{Q}}
\renewcommand{\S}{\mathcal{S}}
\newcommand{\Dtwo}{D^{2\text{-}\mathrm{spinon}}}

\begin{document}

\title{Longitudinal and transverse excitations of the triangular-lattice Heisenberg antiferromagnet from the quantum to the semiclassical limit}

\author{I. L. Pomponio}
\email{pomponio@ifir-conicet.gov.ar}
\author{C. J. Gazza}
\author{E. A. Ghioldi}
\author{A. E. Trumper}
\author{L. O. Manuel}

\affiliation{Instituto de F\'isica Rosario (CONICET) and Facultad de Ciencias Exactas, Ingenier\'ia y Agrimensura, Universidad Nacional de Rosario, 2000 Rosario, Argentina}

\date{\today}

\begin{abstract}
The excitation continua of magnetically ordered triangular-lattice Heisenberg antiferromagnets persist even for spin values larger than $S=1/2$ and have been attributed to different mechanisms, such as multimagnon processes or quasi-free spinons. Here we analyze the evolution of the dynamical structure factor of the triangular-lattice Heisenberg antiferromagnet as a function of the spin $S$ within the $1/\mathcal{N}$-corrected Schwinger-boson theory, where magnons arise as two-spinon bound states and the continuum is made of quasi-free spinon pairs. We separate the structure factor into its purely longitudinal and purely transverse contributions with respect to the local ordered moment, and examine how the semiclassical limit is recovered as $S$ increases. The longitudinal channel exposes a portion of the spinon continuum that is progressively suppressed as the spin increases and shows no Higgs-like mode. In the transverse channels, the bound states converge to the semiclassical magnons, except near the $M$ and $K/2$ points of the Brillouin zone, where the magnon dispersion overlaps with a region of high density of free spinon pair states and splits into two branches. Using the Fierz rearrangement freedom to rewrite the interaction, we show that the high-density region can be shifted away from the magnon poles. This allows us to fit the magnetic spectrum of the nearly isotropic $S=5/2$ triangular-lattice antiferromagnet K$_2$Mn(SeO$_3$)$_2$. The Schwinger-boson theory reproduces both the magnon bands and the continuum as well as nonlinear spin-wave theory does, which raises the question of the nature of the magnetic excitations of this compound.
\end{abstract}

\maketitle

\section{Introduction}\label{sec:intro}

In the semiclassical description of an ordered antiferromagnet the spins are vectors of fixed length $S$, and the excitations, the transverse magnons of linear spin-wave theory (LSWT), are small oscillations of the components perpendicular to the local ordering axis. This approximation is appropriate when $S$ is sufficiently large, but it does not necessarily remain valid as the spin is reduced, and quantum fluctuations have important effects on the ground state and its excitations. In the $S=1/2$ triangular-lattice Heisenberg antiferromagnet (TLHAF), the zero-point fluctuations of the harmonic magnons reduce the ordered moment of the $120^\circ$ state to $m=0.239$ in LSWT, with a spectrum made only of sharp magnons. The next order in $1/S$ strongly renormalizes the magnon dispersion and, because the order is non-collinear, allows magnons to decay into two-magnon states~\cite{Chernyshev2009,Starykh2006,Zhitomirsky2013,Mourigal2013a}, but it  slightly increases the moment, to $m=0.250$~\cite{Chernyshev2009}, driving the magnetic state away from a disordered phase.

Numerical simulations give a smaller moment, $m\simeq0.205$, 41\,\% of the classical value~\cite{Capriotti1999,White2007} and below every spin-wave estimate. This reduction signals the proximity of a quantum melting point and the inclusion of a second-neighbor exchange $J_2\simeq0.06$--$0.07\,J$ is enough to turn its ground state into a quantum spin liquid~\cite{Zhu15,Hu15}. Close to such a point the spectrum of the ordered phase is no longer exhausted by magnons. It acquires a continuum that is believed to be inherited from the excitations of the neighboring disordered phase~\cite{Ghioldi2018,Ghioldi2022,Scheie2024b}. This continuum is present in all spin channels, but it is most easily visible in the longitudinal channel, associated with the fluctuations of the spin component along the ordered moment, where no magnon excitation overlaps with it. In spin-wave theory longitudinal fluctuations enter only at the next order in $1/S$, as a two-magnon continuum~\cite{Mourigal2013a}, and a coherent longitudinal (Higgs) mode is generally prevented by its decay into pairs of Goldstone modes~\cite{Podolsky2011,Pekker2015}.

Continua of this kind have been observed in the $S=1/2$ triangular compound Ba$_3$CoSb$_2$O$_9$, where inelastic neutron scattering (INS) reveals magnons with a strongly renormalized dispersion coexisting with intense continua that extend to high energies~\cite{Ma2016,Ito2017,Macdougal20}, and in the spatially anisotropic
triangular antiferromagnet Cs$_2$CuCl$_4$~\cite{Coldea2001,Coldea2003}. Their origin has been attributed to magnon decay~\cite{Chernyshev2009,Mourigal2013a,Zhitomirsky2013}, to spinons coupled to emergent gauge fields~\cite{Ghioldi2018,Ferrari2019,Ghioldi2022}, and to bond-operator excitations~\cite{Syromyatnikov2022,Syromyatnikov2022b}, but it remains a matter of debate. Tensor-network calculations, meanwhile, have validated the spin model proposed for Ba$_3$CoSb$_2$O$_9$~\cite{Chi2022} and have computed the dynamical structure factor of the isotropic model~\cite{Sherman2023,Drescher2023}. Triangular antiferromagnets with $S>1/2$, which are abundant~\cite{Kajimoto2015,Shu2023,Kim2026,Zhu2026}, would be expected to be well described by semiclassical magnons, but magnon breakdown has been reported in the $S=2$ compound LuMnO$_3$~\cite{Oh2013}, and the nearly isotropic $S=1$ and $S=5/2$ compounds K$_2$Ni(SeO$_3$)$_2$ and K$_2$Mn(SeO$_3$)$_2$ show considerable continua besides the magnon bands~\cite{Kim2026,Zhu2026}.

An alternative to the semiclassical spin-wave framework is provided by parton representations such as the Schwinger-boson theory (SBT) \cite{Arovas1988}. Unlike standard spin-wave expansions, where single-magnon excitations around the ordered moment produce transverse fluctuations, while longitudinal fluctuations involve two magnons, SBT treats longitudinal and transverse fluctuations on an equal footing. SBT elementary degrees of freedom are spin-$1/2$ bosons, the spinons, from whose pairs the spin components are built, and long-range magnetic order emerges as a Bose condensation of the spinons~\cite{Hirsch1989,Sarker1989}. The inclusion of $1/\mathcal{N}$ corrections to the saddle point binds spinon pairs into magnons, which coexist with a two-spinon continuum~\cite{Ghioldi2018,Zhang2022} and become the LSWT magnons in the large-$S$ limit~\cite{Zhang2019}. Within this framework, longitudinal fluctuations therefore can decay into the two-spinon continuum rather than into two-magnon states. With these corrections, the theory captures the magnon dispersion and most of the continuum of the $S=1/2$ compounds Ba$_3$CoSb$_2$O$_9$ and KYbSe$_2$~\cite{Ghioldi2022,Scheie2024b}, and in the $S=1$ antiferromagnet K$_2$Ni(SeO$_3$)$_2$ it reproduces the continuum just above the magnon bands, while spin-wave theory captures its upper edge~\cite{Kim2026}.

Between the quantum and the semiclassical limits lies the physical question of how the bound states turn into semiclassical magnons, where the deviations are stronger, and how the weight of the two-spinon continuum decreases. Its answer determines how the continua of larger-spin antiferromagnets should be interpreted; that of K$_2$Mn(SeO$_3$)$_2$, for instance, has been interpreted as two-magnon scattering~\cite{Zhu2026}. The natural way to follow this evolution is to separate the longitudinal channel from the transverse ones, since this is where the two descriptions differ. For collinear antiferromagnets, the channels can be separated experimentally by polarization analysis~\cite{Schweika2002,Hong2017}. By contrast, in noncollinear antiferromagnets the longitudinal and transverse components are defined relative to the site-dependent local ordered moment. Consequently, their structure factors mix in the laboratory frame, which prevents the longitudinal and transverse~--- in the plane of the magnetic order ---~contributions from being isolated experimentally~\cite{Mourigal2013a}. However, contributions of purely longitudinal and purely transverse origin can still be separated theoretically. Such a separation has been carried out for $S=1/2$ with tensor networks~\cite{Chi2022}, and for $S=1$ it has shown that the high-energy continuum of the TLHAF is mostly longitudinal in spin-wave theory, where it is made of magnon pairs, and mostly transverse in SBT, where it originates from the fractionalization of the magnon into quasi-free spinons~\cite{Kim2026}.

In this work we study the excitation spectrum of the spin-$S$ TLHAF with the $1/\mathcal{N}$-corrected Schwinger-boson theory from $S=1/2$ to $S=50$, and decompose it into longitudinal and transverse channels using the relation between local and laboratory frames of Ref.~\cite{Mourigal2013a}. The longitudinal signal is an incoherent spinon continuum with no Higgs-like peak; its momentum-integrated relative weight falls gradually from 24.0\,\% at $S=1/2$ to 3.9\,\% at $S=5$, with no qualitative change between $S=1$ and $S=5/2$. The transverse bound states approach the LSWT dispersion with increasing S. For the symplectic decoupling of the spin exchange interaction~\cite{Flint2009}, however, the magnon band splits into two branches near the $M$ and $K/2$ Brillouin zone points, remaining distinct up to $S=50$. We trace the splitting to the overlap of the nominal magnon with a high density of free-spinon pairs, and show that an alternative decoupling of the exchange moves the free-spinon pairs away, allowing the SBT modes to approach the LSWT magnon dispersion at lower $S$. As an application, we compare the theory with the neutron spectrum of K$_2$Mn(SeO$_3$)$_2$ and find that it recovers the magnon bands and the continuum as accurately as nonlinear spin-wave theory does~\cite{Zhu2026}, while placing the continuum mostly in the transverse channels, as at $S=1$~\cite{Kim2026}. These results show that SBT, originally developed for antiferromagnets in the strongly quantum regime, is also well suited to describe frustrated systems with intermediate spin values, and connects continuously to the semiclassical limit.

The paper is organized as follows. Section~\ref{sec:model} presents the model, the theory, and the decomposition of the spin operator, and Sec.~\ref{sec:frames} relates the structure factors in the local and laboratory frames. Section~\ref{sec:results} presents the longitudinal and transverse excitations as a function of $S$. Section~\ref{sec:dos} introduces the two-free-spinon density of states and analyzes the role of the mean-field decoupling of the exchange interaction. Section~\ref{sec:k2mn} compares the theory with the experimental data for K$_2$Mn(SeO$_3$)$_2$, and Sec.~\ref{sec:conc} gives the conclusions.

%============================================================================

\section{Model and Schwinger-boson formalism}\label{sec:model}

\begin{figure}[!htb]
\centering
\includegraphics[width=0.95\columnwidth]{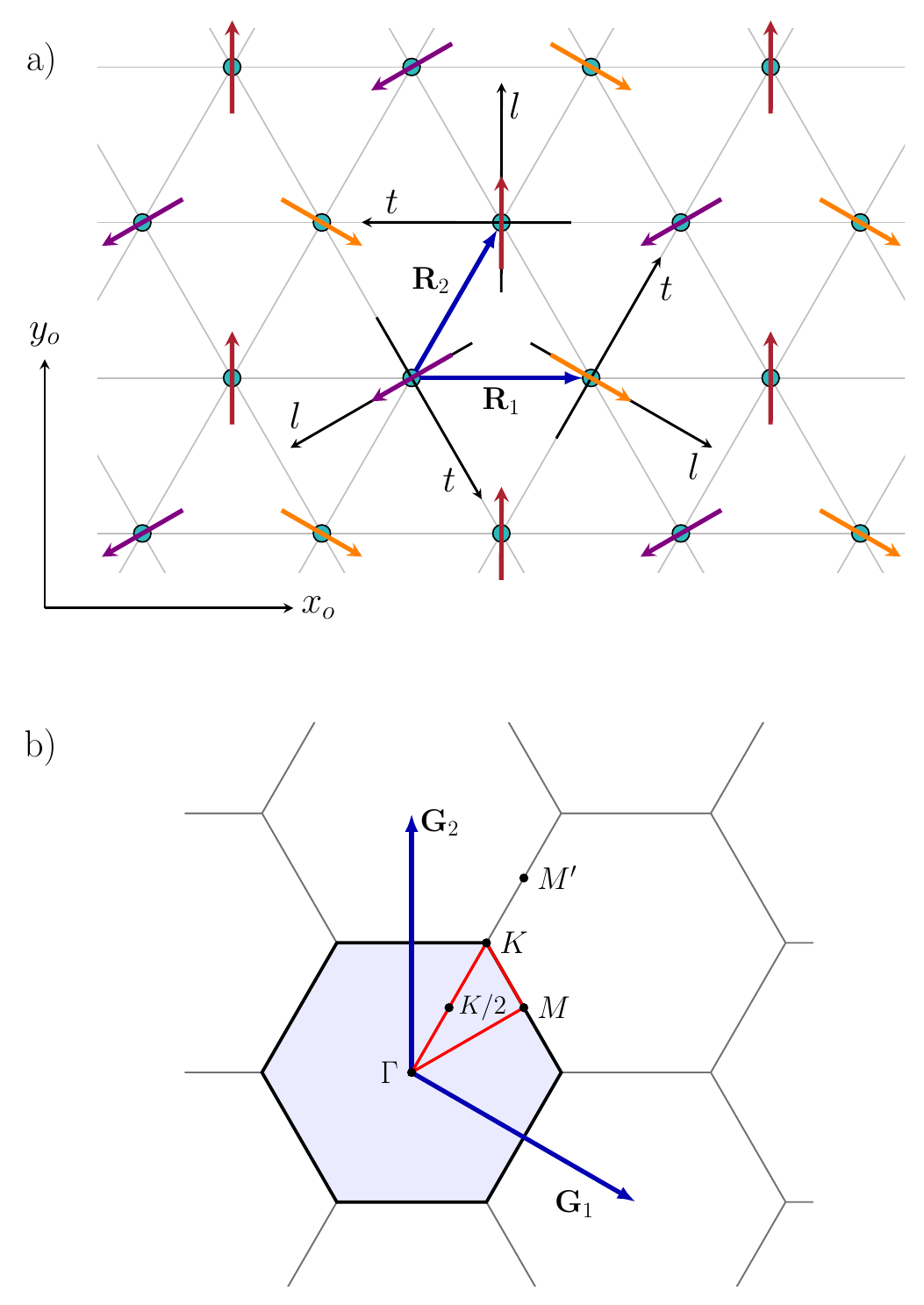}
\caption{a) Local reference frames for the $120^\circ$ N\'eel order on the triangular lattice. The longitudinal and transverse directions in each site are indicated by $l$ and $t$, respectively; $x_o$ and $y_o$ indicate the laboratory frame. b) Reciprocal space, first Brillouin zone (shaded hexagon), and high-symmetry path used to compute the dynamical structure factor.}
\label{fig:frames}
\end{figure}

We consider the Heisenberg antiferromagnet on the triangular lattice with nearest-neighbor exchange $J>0$,
\begin{equation}
  \hat H = J\sum_{\langle ij\rangle} \hat{\bm{S}}_i\cdot \hat{\bm{S}}_j. \label{eq:ham}
\end{equation}
The Schwinger-boson representation writes the spin operators in terms of two bosons per site,
\begin{equation}
  \hat{S}^{\mu}_i = \tfrac12\, \Be^{\dagger}_{i}\,\sigma^{\mu}\,\Be_{i}, \qquad
  \sum_{\sigma}\hat{b}^{\dagger}_{i\sigma}\hat{b}_{i\sigma}=2S,
  \label{eq:sb}
\end{equation}
with $\Be^{\dagger}_i=(\hat{b}^{\dagger}_{i\uparrow},\hat{b}^{\dagger}_{i\downarrow})$ and $\sigma^{\mu}$ the Pauli matrices. The local constraint fixes the number of bosons at each site to $2S$~\cite{Arovas1988,Read1991}. The two $SU(2)$-invariant link operators
\begin{equation}
  \hat A_{ij} = \tfrac12\big( \hat{b}_{i\uparrow} \hat{b}_{j\downarrow}-\hat{b}_{i\downarrow} \hat{b}_{j\uparrow}\big), \quad
  \hat B_{ij} = \tfrac12\big( \hat{b}^{\dagger}_{i\uparrow} \hat{b}_{j\uparrow} + \hat{b}^{\dagger}_{i\downarrow} \hat{b}_{j\downarrow}\big)
  \label{eq:AB}
\end{equation}
create a singlet on the bond and make it resonate, respectively. The exchange interaction is written in terms of them as~\cite{Ceccatto1993,Flint2009}
\begin{equation}
   \hat{\bm{S}}_i\cdot \hat{\bm{S}}_j=\nord{\hat B^{\dagger}_{ij}\hat B_{ij}}-\hat A^{\dagger}_{ij}\hat A_{ij}.
  \label{eq:std}
\end{equation}
Since the identity
\begin{equation}
\nord{\hat B^{\dagger}_{ij}\hat B_{ij}}+\hat A^{\dagger}_{ij}\hat A_{ij}=S^2
\label{eq:fierz1}
\end{equation}
holds on the physical subspace, it is possible to write one type of link operators in terms of the others. Therefore, Eq.~\eqref{eq:std}, known as the symplectic-$\mathcal{N}$ form for the isotropic exchange interaction~\cite{Flint2009}, is one member of a family of equivalent ways of writing the interaction introduced in Sec.~\ref{sec:dos}. This form is used for all results of Sec.~\ref{sec:results}, while other rearrangements are explored in Secs.~\ref{sec:dos} and \ref{sec:k2mn}.

\textit{Local reference frame.} We assume the magnetic order lies in the $xy$ plane without loss of generality [Fig.~\ref{fig:frames}(a)], taking the lattice parameter $a=1$. In particular, we focus on the $120^\circ$ ordered state, described by the magnetic wave vector $\mathbf{Q}=(2\pi/3,2\pi/\sqrt{3})$, a corner of the Brillouin zone, the $K$ point [Fig.~\ref{fig:frames} b)]; $\Gamma$ is the zone center, $M$ the midpoint of an edge, and $K/2$ and $M/2$ the midpoints of the segments $\Gamma K$ and $\Gamma M$. The ordered moment at site $i$ points along $(\cos\Theta_i,\sin\Theta_i,0)$, with $\Theta_i=\mathbf{Q}\cdot\mathbf{r}_i$. We work in a local reference frame $\{x,y,z\}$, obtained by rotating the laboratory frame $\{x_o,y_o,z_o\}$ by $\Theta_i$ about the $z$ axis at each site, in which the ordered moment points along the local $x$ axis:
\begin{equation}
\begin{split}
  \hat{S}^{x_o}_i &= \hat{S}^{x}_i\cos\Theta_i - \hat{S}^{y}_i\sin\Theta_i, \\
  \hat{S}^{y_o}_i &= \hat{S}^{x}_i\sin\Theta_i + \hat{S}^{y}_i\cos\Theta_i, \\ 
  \hat{S}^{z_o}_i &= \hat{S}^{z}_i . 
\end{split}
\label{eq:rot}
\end{equation}
We denote by $\hat{\tilde{\mathbf S}}_i=(\hat{S}^{x}_i,\hat{S}^{y}_i,\hat{S}^{z}_i)$ the spin operators in the local frame, with $\hat{ \tilde S}^{\pm}_i=\hat{S}^{x}_i\pm i\hat{S}^{y}_i$, and write $\hat{S}^{l}_i\equiv \hat{S}^{x}_i$ and $\hat{S}^{t}_i\equiv \hat{S}^{y}_i$ for the longitudinal and in-plane transverse components respectively. In this reference frame the ordered state is translationally invariant and, in the bosonic representation, the local-frame spinor is $\mathbf{a}_i=\mathcal{U}_i\mathbf{b}_i$, with
$\mathbf{a}^{\dagger}_i=(\hat a^{\dagger}_{i\uparrow},\hat a^{\dagger}_{i\downarrow})$ and
$\mathcal{U}_i=e^{i\Theta_i\sigma^z/2}$, that is, $\hat a_{i\sigma}=e^{i\sigma\Theta_i/2}\hat b_{i\sigma}$.

\textit{Large-$\mathcal{N}$ scheme.} We outline here the main steps of the large-$\mathcal{N}$ calculation, whose technical details are given in Refs.~\cite{Ghioldi2018,Zhang2019,Pomponio2024}. The expansion is organized in powers of $1/\mathcal{N}$, where $\mathcal{N}$ is the number of boson flavors per site. The two flavors of Eq.~\eqref{eq:sb} are generalized to $\mathcal{N}$ preserving the symplectic (time-reversal) structure of the spin~\cite{Flint2009}, and the constraint is rescaled to $\mathcal{N}S$ bosons per site, so that the saddle-point approximation becomes exact in the limit $\mathcal{N}\to\infty$. The physical case corresponds to $\mathcal{N}=2$.  Written in terms of the link operators, Eq.~\eqref{eq:std}, the exchange is quartic in the bosons, and the constraint of Eq.~\eqref{eq:sb} must hold at every site.

In the path integral formulation, the constraint is enforced by a Lagrange multiplier $\lambda_i$, whereas the terms quadratic in the link operators are decoupled by means of Hubbard-Stratonovich (HS) transformations~\cite{Trumper1997,Ghioldi2018}, which yield auxiliary complex HS fields. Since the link operators are invariant under global $SU(2)$ spin rotations, so are the HS fields, and the decoupling therefore preserves the spin-rotational symmetry of the Hamiltonian. The boson coherent states then enter only quadratically, coupled to these fields, and can be integrated out. The resulting effective action of the auxiliary fields is treated in two steps: its saddle point, a mean-field theory of free spinons in which the constraint holds on average, and the Gaussian fluctuations around it, including those of $\lambda_i$, which give the $1/\mathcal{N}$ corrections. The dynamical susceptibility follows from adding to the action source fields $j$ coupled to the spin components parallel and perpendicular to the ordered moment, and differentiating with respect to them.

Formally, once the bosons are integrated out, the partition function is a functional integral over the auxiliary complex HS fields and $\lambda_i$ \cite{Negele1998}, collectively denoted $\phi$,  
\begin{equation}
  \mathcal{Z}[j] = \int \mathcal{D} [\bar{\phi},\phi] e^{-S_{eff} (\bar{\phi}, \phi, j)}
\end{equation}
with the effective action
\begin{equation}
  S_{eff} (\bar{\phi}, \phi, j) = S_{0} (\bar{\phi}, \phi) + \frac{1}{2} \text{Tr} \ln \mathcal{G}^{-1} (\bar{\phi}, \phi, j)
\end{equation}
where $S_{0}$ is a quadratic term in the auxiliary fields $\bar{\phi},\phi$ and $\mathcal{G}^{-1}$ is the dynamical matrix~\cite{Ghioldi2018,Pomponio2024}. Expanding this action to second order around the saddle point yields the leading $1/\mathcal{N}$ correction, which corresponds to Gaussian fluctuations of the auxiliary fields \cite{Ghioldi2018,Zhang2019,Zhang2022}.

In this framework, the elementary excitations at the saddle point level are free spinons coupled to the static and homogeneous auxiliary fields. Since a spin excitation involves a pair of spinons, the saddle-point susceptibility presents a two-spinon continuum accompanied, in the ordered phase, by spurious single-spinon poles in which one spinon of the pair belongs to the condensate~\cite{Mezio2011,Mezio2012,Ghioldi2015}, and the true collective modes are not captured at this level~\cite{Ghioldi2018}. The Gaussian fluctuations of the auxiliary fields correct the susceptibility at order $1/\mathcal{N}$ and introduce an effective interaction between spinons. This correction cancels exactly the single-spinon poles~\cite{Zhang2022}, and the new poles from the RPA propagator give the two-spinon bound state dispersion~--- the magnons ---~which coexist with a two-spinon continuum at intermediate and high energies~\cite{Ghioldi2018,Zhang2019}. It also reduces the deviation from the sum rule $\int d\omega\sum_{\Rq}\S(\Rq,\omega)=NS(S+1)$, which for $S=1/2$ is exceeded by a factor of 1.5 at the saddle point and 1.2 with the $1/\mathcal{N}$ correction~\cite{Ghioldi2018}. For $S\to\infty$ the corrected susceptibility reproduces exactly the LSWT dispersion and magnon spectral weights~\cite{Zhang2019}.

\textit{Longitudinal and transverse fluctuations.} Spin-wave theory and the Schwinger-boson theory can be compared at the level of the spin operators. Let $l$, $t$, 
and $z$ be the local longitudinal, in-plane transverse, and out-of-plane directions respectively. In the Holstein--Primakoff representation
\begin{equation}
\begin{split}
  \hat{S}^{l}_i &= S-\hat n_i, \\
  \hat{S}^{t}_i &\simeq \sqrt{\frac{S}{2}}\,(\hat c_i+\hat c_i^{\dagger}), \\
  \hat{S}^{z}_i &\simeq -i\sqrt{\frac{S}{2}}\,(\hat c_i-\hat c_i^{\dagger}),
\end{split}
\end{equation}
with $\hat n_i=\hat c^{\dagger}_i\hat c_i$ the magnon number. The transverse components are linear in the magnons and carry the single-magnon poles of LSWT, with a weight of order $S$; the longitudinal fluctuation, $\delta S^l_i=-(\hat n_i-\langle\hat n_i\rangle)$, is bilinear and gives a two-magnon continuum of order $S^0$, which enters one order in $1/S$ below the magnons~\cite{Mourigal2013a}. In the Schwinger-boson theory, the ordered moment is a condensate that manifests in the local frame as $\langle\hat a_{i\uparrow}\rangle=\langle\hat a_{i\downarrow}\rangle=\sqrt m$, with $m$ the local magnetization at the saddle point. Writing the boson operator as the combination of its condensed and normal contributions, $\hat a_{i\sigma}=\sqrt m+ \delta \hat a_{i\sigma}$ and defining $\hat d_{i\pm}=(\delta \hat a_{i\uparrow}\pm \delta \hat a_{i\downarrow})/\sqrt2$, Eq.~\eqref{eq:sb} gives
\begin{equation}
\begin{alignedat}{3}
  \hat{S}^{l}_i &= m+{} && \sqrt{\tfrac{m}{2}}\,(\hat d_{i+}+\hat d_{i+}^{\dagger})
            && {}+\tfrac12\,\delta \hat {\mathbf a}^{\dagger}_i\sigma^{x} \delta \hat{\mathbf a}_i,\\
  \hat{S}^{t}_i &=        && i \sqrt{\tfrac{m}{2}}\,(\hat d_{i-}-\hat d_{i-}^{\dagger})
            && {}+\tfrac12\,\delta \hat {\mathbf a}^{\dagger}_i\sigma^{y}\delta \hat {\mathbf a}_i,\\
  \hat{S}^{z}_i &=       && \sqrt{\tfrac{m}{2}}\,(\hat d_{i-}+\hat d_{i-}^{\dagger})
            && {}+\tfrac12\,\delta \hat{\mathbf a}^{\dagger}_i\sigma^{z} \delta \hat{\mathbf a}_i .
\end{alignedat}
\end{equation}

Only the longitudinal component has a classical part, the ordered moment $m$, and all three have a linear and bilinear parts in the non-condensed spinons. The linear parts produce the single-spinon poles of the saddle point, which the $1/\mathcal{N}$ correction cancels; the bilinear parts are spinon pairs, bound into magnons in the transverse channels and forming a continuum of order $S^0$ in the longitudinal one~\cite{Zhang2022}. In SBT, the magnons and the longitudinal continuum thus share a common origin, spinon pairs, and emerge from the same calculation. Moreover, these channels are not independent, since the local constraint in Eq.~\eqref{eq:sb} couples the longitudinal and transverse fluctuations nontrivially. Spin-wave theory also describes the longitudinal continuum in terms of pairs, but of free magnons rather than interacting spinons, and this difference in the nature of the pairs determines how the longitudinal spectral weight is distributed in momentum and energy.

\textit{Susceptibility in the local frame.} The dynamical spin susceptibility is
\begin{equation}
  \chi ^{\mu \nu} (\mathbf{q},i\omega) = \frac{\partial ^2 \ln \mathcal{Z}[j] }{ \partial j^{\mu} _{\mathbf{q},i\omega} \partial j^\nu _{-\mathbf{q},-i\omega} },
\label{eq:suscept}
\end{equation}
where $j^\mu _{\mathbf{q},i\omega}$ is the Fourier transform of the source field coupled to
the spin component $\mu$. We couple the sources to the spin components in the local frame,
\begin{equation}
    \mathbf{j}_i \cdot \tilde{\mathbf{S}}_i =  j_i ^l S_i ^l + j_i ^t S_i ^t + j_i ^z S_i ^z,
\end{equation}
so that $j^l_i$ follows the ordered moment and $j^t_i$ stays perpendicular to it in the plane
of the order [Fig.~\ref{fig:frames}(a)]. In terms of the local-frame boson coherent states,
\begin{equation*}
     \mathbf{j}_i \cdot \tilde{\mathbf{S}}_i = j^+_i\,\bar{a}_{i\uparrow} a _{i\downarrow} + j^-_i\,\bar{a}_{i\downarrow} a _{i\uparrow} +  \frac{j_i ^z}{2} \left( \bar{a}_{i\uparrow} a _{i\uparrow} - \bar{a}_{i\downarrow} a _{i\downarrow} \right),
\end{equation*}
where $j^{\pm}_i=\tfrac12(j^l_i\mp i j^t_i)$ couple to the local ladder operators $\tilde{S}_i ^+ = \bar{a}_{i\uparrow} a_{i\downarrow}$
and $\tilde{S}_i ^- = \bar{a}_{i\downarrow} a_{i\uparrow}$. We define $\chi^{ab}(\mathbf q,i\omega)$, with
$a,b=\pm$, as in Eq.~\eqref{eq:suscept} with the derivatives taken with respect to $j^{a}_{\mathbf q,i\omega}$ and $j^{b}_{-\mathbf q,-i\omega}$. In terms of them, the elements of the dynamical
susceptibility tensor are
\begin{widetext}
\begin{equation}
\begin{split}
     \chi  ^{ll} (\textbf{q},i\omega) &= \tfrac14\left[\chi  ^{--} (\textbf{q},i\omega) +  \chi  ^{-+} (\textbf{q},i\omega) +  \chi  ^{+-} (\textbf{q},i\omega) +  \chi  ^{++} (\textbf{q},i\omega)\right], \\
    \chi ^{tt} (\textbf{q},i\omega) &= \tfrac14\left[- \chi  ^{--} (\textbf{q},i\omega) +  \chi  ^{-+} (\textbf{q},i\omega) +  \chi  ^{+-} (\textbf{q},i\omega) -  \chi  ^{++} (\textbf{q},i\omega)\right], \\
     \chi  ^{lt} (\textbf{q},i\omega) &= \tfrac{i}{4}\left[ \chi  ^{--} (\textbf{q},i\omega) -  \chi  ^{-+} (\textbf{q},i\omega) +  \chi  ^{+-} (\textbf{q},i\omega) -  \chi  ^{++} (\textbf{q},i\omega) \right], \\
     \chi  ^{tl} (\textbf{q},i\omega) &= \tfrac{i}{4}\left[ \chi  ^{--} (\textbf{q},i\omega) +  \chi  ^{-+} (\textbf{q},i\omega) -  \chi  ^{+-} (\textbf{q},i\omega) -  \chi  ^{++} (\textbf{q},i\omega) \right].
\end{split}
\end{equation}
\end{widetext}
Each $\chi^{\mu\nu}$ is the sum of the saddle-point contribution and the $1/\mathcal{N}$ correction from the Gaussian fluctuations of the auxiliary fields described above. The next section relates these local susceptibilities to the dynamical structure factor measured in the laboratory frame.

%============================================================================
\section{Dynamical structure factor in local and laboratory reference frames}\label{sec:frames}

In the laboratory reference frame, the dynamical spin structure factor (DSSF) is defined by
\begin{equation}
  \S^{\alpha_o\beta_o}(\Rq,\omega)=\int_{-\infty}^{\infty}\frac{dt}{2\pi}\,e^{i\omega t}
  \big\langle \hat{S} ^{\alpha_o}_{\Rq}(t)\, \hat{S} ^{\beta_o}_{-\Rq}(0)\big\rangle ,
  \label{eq:dsfdef}
\end{equation}
where $\hat{S}^{\alpha_o}_{\Rq}=N^{-1/2}\sum_i \hat{S}^{\alpha_o}_i e^{i\Rq\cdot\Rr_i}$, with $N$ the number of sites. The entries of the laboratory structure factor are given in terms of the local ones by the relations derived for commensurate non-collinear antiferromagnets in Ref.~\cite{Mourigal2013a}, written here for in-plane order along the local $x$ axis,
\begin{equation}
\begin{split}
  \S^{x_o x_o}(\Rq,\omega)={}\tfrac14\Big[&\S^{xx}(\Rq+\Q,\omega)+\S^{xx}(\Rq-\Q,\omega)\\
  +&\S^{yy}(\Rq+\Q,\omega)+\S^{yy}(\Rq-\Q,\omega)\Big]\\
  +\tfrac{i}{4}\Big[&\S^{xy}(\Rq-\Q,\omega)-\S^{xy}(\Rq+\Q,\omega)\\
  -&\S^{yx}(\Rq-\Q,\omega)+\S^{yx}(\Rq+\Q,\omega)\Big],
\end{split}
\end{equation}
while $\S^{y_o y_o}(\Rq,\omega)=\S^{x_o x_o}(\Rq,\omega)$ and $\S^{z_o z_o}(\Rq,\omega)=\S^{zz}(\Rq,\omega)$.
In the local axes, $x=l$ is the longitudinal direction, $y=t$ the in-plane transverse one, and $z$, which the rotation leaves unchanged, the out-of-plane transverse one. The total structure factor is the sum of a part diagonal in the local axes and a part that mixes them,
\begin{align}
  \S^{\mathrm{tot}}(\Rq,\omega)&\equiv \S^{x_o x_o}(\Rq,\omega)+\S^{y_o y_o}(\Rq,\omega)+\S^{z_o z_o}(\Rq,\omega) \nonumber\\
  &=\S^{\mathrm{diag}}(\Rq,\omega)+\S^{\mathrm{mix}}(\Rq,\omega),
  \label{eq:tot}
\end{align}
with
\begin{equation}
\begin{split}
  \S^{\mathrm{diag}}(\Rq,\omega)={}&\S^{zz}(\Rq,\omega)+\S^{L}(\Rq,\omega)+\S^{\perp}(\Rq,\omega),\\
  \S^{L}(\Rq,\omega)={}&\tfrac12\big[\S^{xx}(\Rq+\Q,\omega)+\S^{xx}(\Rq-\Q,\omega)\big],\\
  \S^{\perp}(\Rq,\omega)={}&\tfrac12\big[\S^{yy}(\Rq+\Q,\omega)+\S^{yy}(\Rq-\Q,\omega)\big],
\end{split}
  \label{eq:diag}
\end{equation}
and
\begin{equation}
\begin{split}
  \S^{\mathrm{mix}}(\Rq,\omega)=\tfrac{i}{2}\Big[&\S^{yx}(\Rq+\Q,\omega)-\S^{yx}(\Rq-\Q,\omega)\\
  -&\S^{xy}(\Rq+\Q,\omega)+\S^{xy}(\Rq-\Q,\omega)\Big].
\end{split}
  \label{eq:mix}
\end{equation}
We call $\S^{L}$ the pure longitudinal and $\S^{\perp}$ the pure transverse components. The mixed contribution $\S^{\mathrm{mix}}$ appears because the magnetic order is non-collinear. The entry $\S^{zz}$ is also a purely transverse signal, since the order lies in the $xy$ plane, and $\S^{\perp}$ refers only to the pure transverse component in the $xy$ plane. If the magnetic order lies in the $xy$ plane, polarized neutron scattering can separate the out-of-plane transverse contribution $\S^{zz}$ from the rest. This cannot be done for the in-plane excitations because of the non-collinear character of the magnetic order.

The dynamical structure factor is related to the susceptibility of Eq.~\eqref{eq:suscept},
continued to real frequencies, $i\omega\to\omega+i\eta$, by the fluctuation--dissipation
theorem, which for diagonal and off-diagonal entries reads 
\begin{equation}
  \S^{\mu\nu}(\Rq,\omega) = \frac{1}{\pi}\,\frac{1}{1-e^{-\beta\omega}}\, \left[ \chi^{\mu\nu}  (\Rq,\omega+i\eta) \right] '',
  \label{eq:fdt} 
\end{equation}
with
\begin{equation}
  \left[ \chi ^{\mu\nu}(\Rq,\omega) \right] '' = \frac{1}{2i}\Big[\chi^{\mu\nu}(\Rq,\omega)-\left(\chi^{\nu\mu}(\Rq,\omega) \right)^* \Big],
  \label{eq:chipp}
\end{equation}
where $\eta$ is an infinitesimal positive parameter that sets the artificial broadening of the spectra.

The local-frame susceptibility, from which these components are obtained through Eq.~\eqref{eq:fdt}, is computed with the formalism of Sec.~\ref{sec:model}.

%============================================================================

\section{Longitudinal and transverse excitations}\label{sec:results}

In this section we present the dynamical structure factor and its longitudinal, transverse, and mixed components, Eqs.~\eqref{eq:diag} and \eqref{eq:mix}, at zero temperature. All calculations are performed in the thermodynamic limit. Since the bandwidth grows linearly with $S$, frequencies are given in units of $2SJ$, and the artificial broadening is given as $\eta/2S$ in each figure. All the spectra include the $1/\mathcal{N}$ correction to the saddle point; the
only saddle-point quantity is the two-free-spinon density of states of Sec.~\ref{sec:dos}.

\begin{figure*}[p]
\centering
\includegraphics[width=\textwidth]{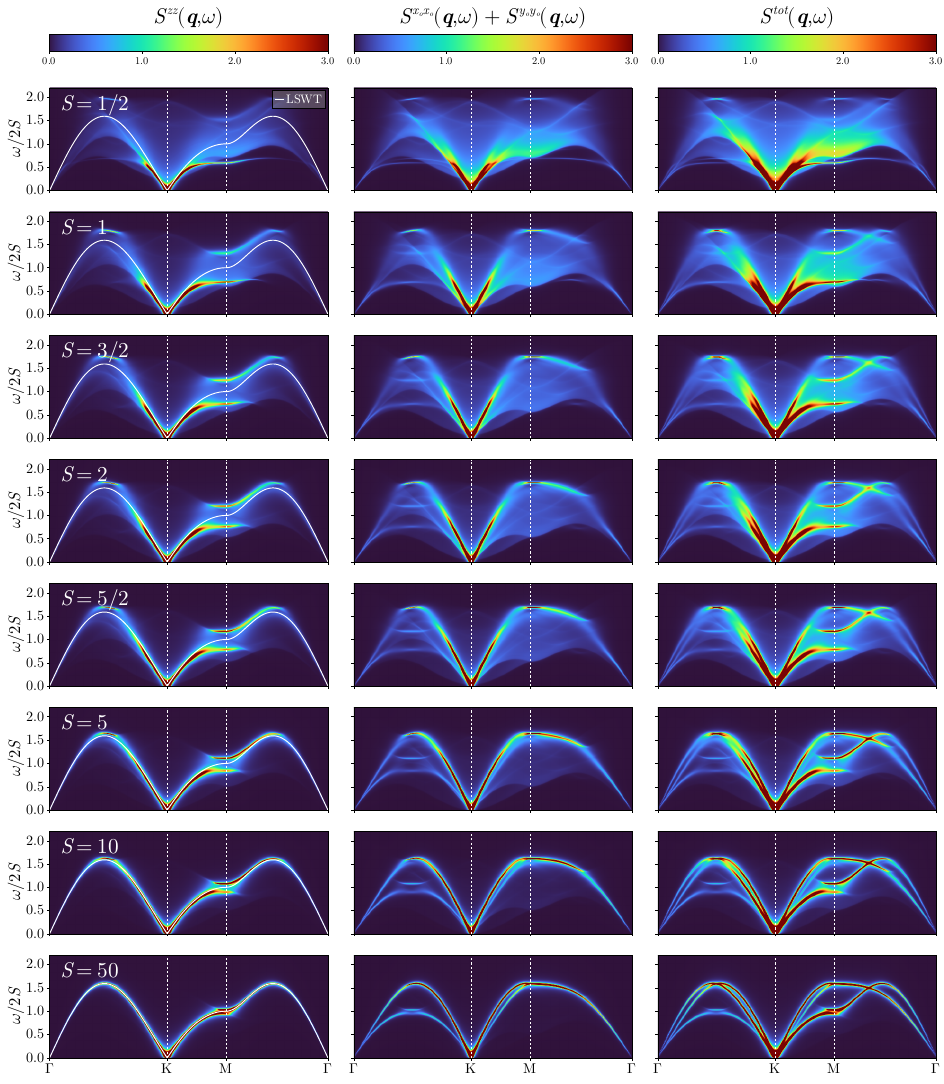}
\caption{Evolution with the spin size of the DSSF entries in the laboratory reference frame, $\S^{zz}(\Rq,\omega)$ (column 1) and $\S^{x_ox_o}(\Rq,\omega)+\S^{y_oy_o}(\Rq,\omega)$ (column 2), and of the total dynamical structure factor $\S^{\mathrm{tot}}(\Rq,\omega)$ (column 3), along a high-symmetry path of the first Brillouin zone. Rows: $S=1/2$, $1$, $3/2$, $2$, $5/2$, $5$, $10$, $50$. The solid white lines represent the LSWT dispersion relation $\omega_{\mathbf{q}}$. The artificial broadening is $\eta/2S = 0.01$.}
\label{fig:evol}
\end{figure*}

\begin{figure*}[p]
\centering
\includegraphics[width=\textwidth]{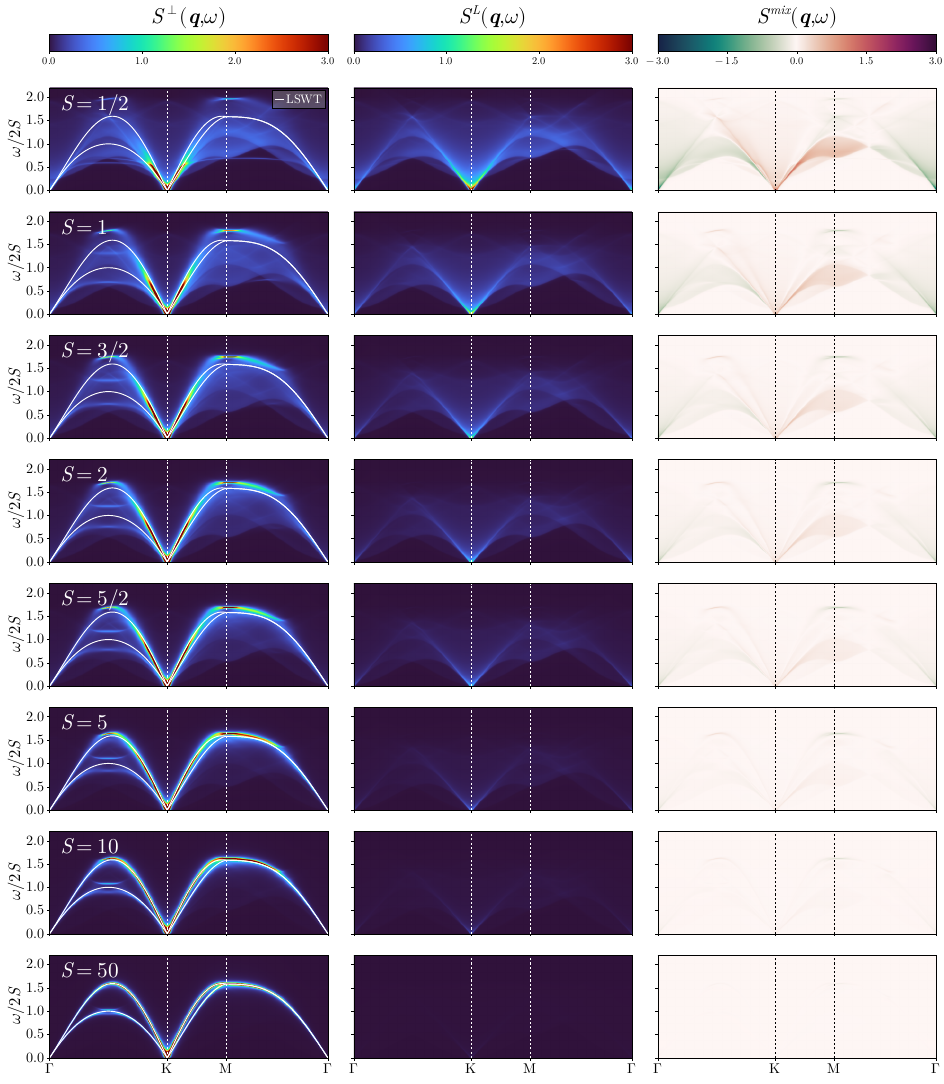}
\caption{Evolution with the spin size of the pure transverse $\S^{\perp}(\Rq,\omega)$ (column 1), pure
longitudinal $\S^{L}(\Rq,\omega)$ (column 2), and mixed $\S^{\mathrm{mix}}(\Rq,\omega)$ (column 3) entries of the DSSF, along a high-symmetry path of the first Brillouin zone. Rows as in Fig.~\ref{fig:evol}. The solid white lines show the LSWT dispersion relations $\omega_{\mathbf{q}+\mathbf{Q}}$ and $\omega_{\mathbf{q}-\mathbf{Q}}$. The artificial broadening is $\eta/2S = 0.01$.}
\label{fig:decomp}
\end{figure*}

\subsection{Evolution of the dynamical structure factor with spin size}\label{sec:evolS}

The central results are condensed in Figs.~\ref{fig:evol} and \ref{fig:decomp}, which show the evolution of the
different components of the dynamical structure factor with the spin $S$ in the laboratory and in the local frames.

\begin{figure*}[!htb]
\centering
\includegraphics[width=\textwidth]{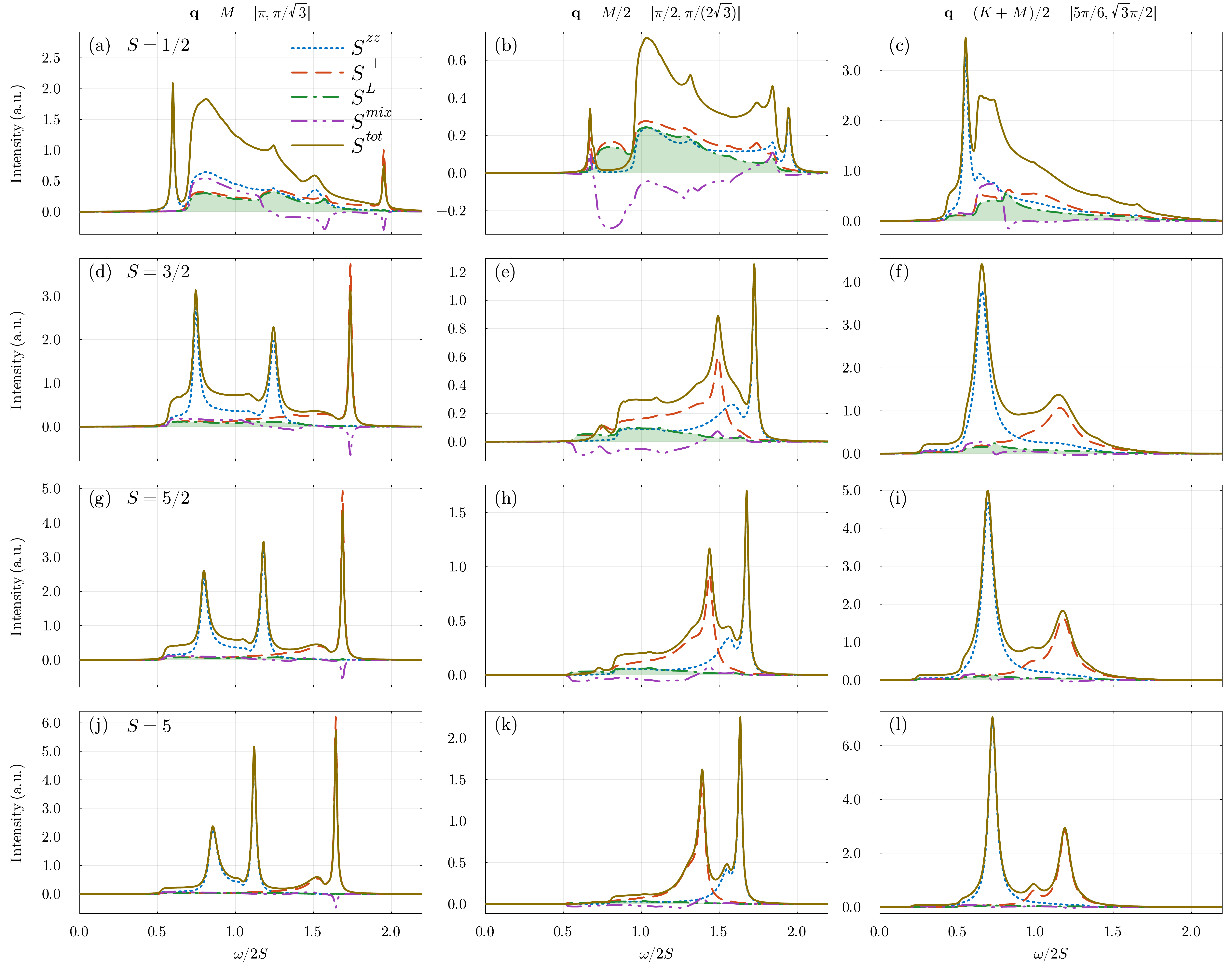}
\caption{Constant-momentum cuts of the contributions to the DSSF $\mathcal{S}(\mathbf{q},\omega)$ for $S=1/2$ [(a)--(c)], $S=3/2$ [(d)--(f)], $S=5/2$ [(g)--(i)], and $S=5$ [(j)--(l)]. The columns correspond to the momenta $M$, $M/2$, and $(K+M)/2$ along the high-symmetry path, respectively. The pure longitudinal contribution is shaded below its curve for clarity. The artificial broadening is $\eta/2S=0.01$.}
\label{fig:cuts}
\end{figure*}

The first striking feature is that the excitation continuum, associated in this theory with quasi-free spinon pairs, keeps an appreciable intensity up to spin values as large as $S=5$, and even at $S=10$ some trace of it remains. The increase of the spin is accompanied by a decrease of the pure longitudinal and mixed contributions (columns 2 and 3 of Fig.~\ref{fig:decomp}), while the spectral weight of the transverse excitations increases and states of higher coherence (bands) are formed.

The first columns of Figs.~\ref{fig:evol} and \ref{fig:decomp} include, together with the Schwinger-boson results for the transverse modes $\S^{zz}$ and $\S^{\perp}$, the bands of LSWT, for a quantitative comparison between the two theories. In both cases, as the spin increases, the bands of two-spinon bound states acquire more coherence and tend to collapse onto the LSWT bands. However, for the symplectic decoupling used in this section (see Eq. \eqref{eq:std}), at the $M$ point in $\S^{zz}$, and at the $K/2$ point in $\S^{\perp}$, SBT requires very large values of $S$ to collapse its dispersion onto the LSWT. At these points, a splitting of the excitation into two bands persists, with the two branches nearly symmetric about the LSWT energy, $\omega_M=2SJ$ at $M$; this is a level repulsion, whose origin is discussed in Sec.~\ref{sec:dos}. Their separation decreases only as $\Delta\omega/2SJ\simeq0.6/\sqrt S$, more slowly than the $1/S$ renormalization that nonlinear spin-wave theory gives at $M$~\cite{Mourigal2013a}, and even at $S=50$ a slight discrepancy remains.

In the triangular antiferromagnet treated with Schwinger bosons the large-$S$ limit is thus approached slowly, with quantum features up to very large spin values, although for $S\to\infty$ the theory recovers LSWT exactly~\cite{Zhang2019}. It is around these same points that nonlinear spin-wave theory introduces the most significant corrections~\cite{Chernyshev2009}, and it is also there that series-expansion calculations found a rotonlike minimum of the dispersion~\cite{Zheng2006} that departs significantly from LSWT, later observed by neutron scattering in the triangular compound Ba$_3$CoSb$_2$O$_9$~\cite{Ma2016,Ito2017}.

The splittings at $M$ and $K/2$ are a single phenomenon. In the three-sublattice structure, the magnon dispersion has three branches, $\omega_{\Rq}$, $\omega_{\Rq+\Q}$, and $\omega_{\Rq-\Q}$. Since $K=\Q$, the point $K/2+\Q=\tfrac32\Q$ is equivalent, up to a reciprocal lattice vector, to another mid-edge point of the Brillouin zone, $M'$, which is related to $M$ by symmetry [Fig. \ref{fig:frames} b)]. The anomaly of $\S^{\perp}$ at $K/2$ is therefore that of the local in-plane transverse component at $M$, so it is enough to study this point.

The constant-$\Rq$ cuts at momenta along the high-symmetry path, Fig.~\ref{fig:cuts}, show how this evolution happens at different momenta; although some peaks gain coherence as the spin increases, even at $S=5$ there are continua that are not negligible. At $S=1/2$ the lowest magnon is already a sharp bound state below the onset of the continuum at $M$ and $(K+M)/2$, but most of the weight is a broad continuum in which the longitudinal signal is as large as the transverse ones; at $M/2$ the spectrum is essentially a continuum. As $S$ grows the bound states sharpen in all three cuts, but the continuum does not vanish uniformly: at $M/2$ the in-plane transverse magnon keeps a low-energy tail of two-spinon states up to $S=5$, and at $M$ the upper in-plane transverse branch, $\omega_{M\pm\Q}$, lies above its LSWT energy and approaches it only slowly. The mixed signal $\S^{\mathrm{mix}}$, an interference term between the longitudinal and in-plane transverse fluctuations at $\Rq\pm\Q$, is not positive definite. It assumes negative values over most of the continuum at $M/2$ and has sharp negative features at the upper branch at $M$. The two branches at $M$ discussed above are seen directly in the first column panels of Fig. \ref{fig:cuts}, where the peaks of $\S^{zz}$ approach $\omega/2S=1$ from below and above as $S$ grows, while the spectral weight moves from the lower to the upper branch.

The longitudinal signal, the fluctuations of the spin component along the ordered moment, can be seen in column 2 of Fig.~\ref{fig:decomp} and in the constant-momentum cuts of Fig.~\ref{fig:cuts}. Although it is intense for $S=1/2$, none of the cases analyzed exhibit a coherent peak that would indicate a Higgs mode. As mentioned above, the Goldstone modes can prevent such a peak by allowing the longitudinal mode to decay into a continuum of spinons~\cite{Podolsky2011}. The same holds in spin-wave theory once the longitudinal two-magnon continuum, which enters one order in $1/S$ below the magnons, is included (Sec.~\ref{sec:model}), so the absence of a Higgs peak does not distinguish the two theories; the shape of the continuum does. The longitudinal susceptibility may thus not be the most direct probe of Higgs modes, and a scalar susceptibility has been proposed as an alternative~\cite{Podolsky2011,Gazit2013}, which could be accessed through Raman spectroscopy~\cite{Weidinger2015}. Finally, the longitudinal signal $\S^{L}$, together with the mixed signal $\S^{\mathrm{mix}}$, loses practically all its spectral weight at $S=50$, as the excitations become semiclassical and purely transverse.

\subsection{Momentum-integrated dynamical structure factor}\label{sec:resint}

A quantity of experimental interest, which also helps to analyze the results, is the momentum-integrated dynamical structure
factor,
\begin{equation}
  \S(\omega)=\frac1N\sum_{\Rk}\S^{\mathrm{tot}}(\Rk,\omega).
  \label{eq:Sint}
\end{equation}

It is similar to a density of states and indicates the energy transfers at which excitations are most likely to be produced in a neutron-scattering experiment. Having a theory to interpret it allows us to distinguish which fraction of the excitations has longitudinal character, resolved in frequency. By the definition of the mixed contribution, Eq.~\eqref{eq:mix}, integrating the structure factor over the first Brillouin zone necessarily makes it vanish, $\S^{\mathrm{mix}}(\omega)=0$, since the sums over $\Rq$ of $\S^{\mu\nu}(\Rq+\Q,\omega)$ and of $\S^{\mu\nu}(\Rq-\Q,\omega)$ coincide. From a theoretical standpoint, then, this quantity can be exactly decomposed into purely longitudinal and purely transverse parts, the latter comprising in-plane and out-of-plane components.
\begin{figure}[!htb]
\centering
\includegraphics[width=0.95\columnwidth]{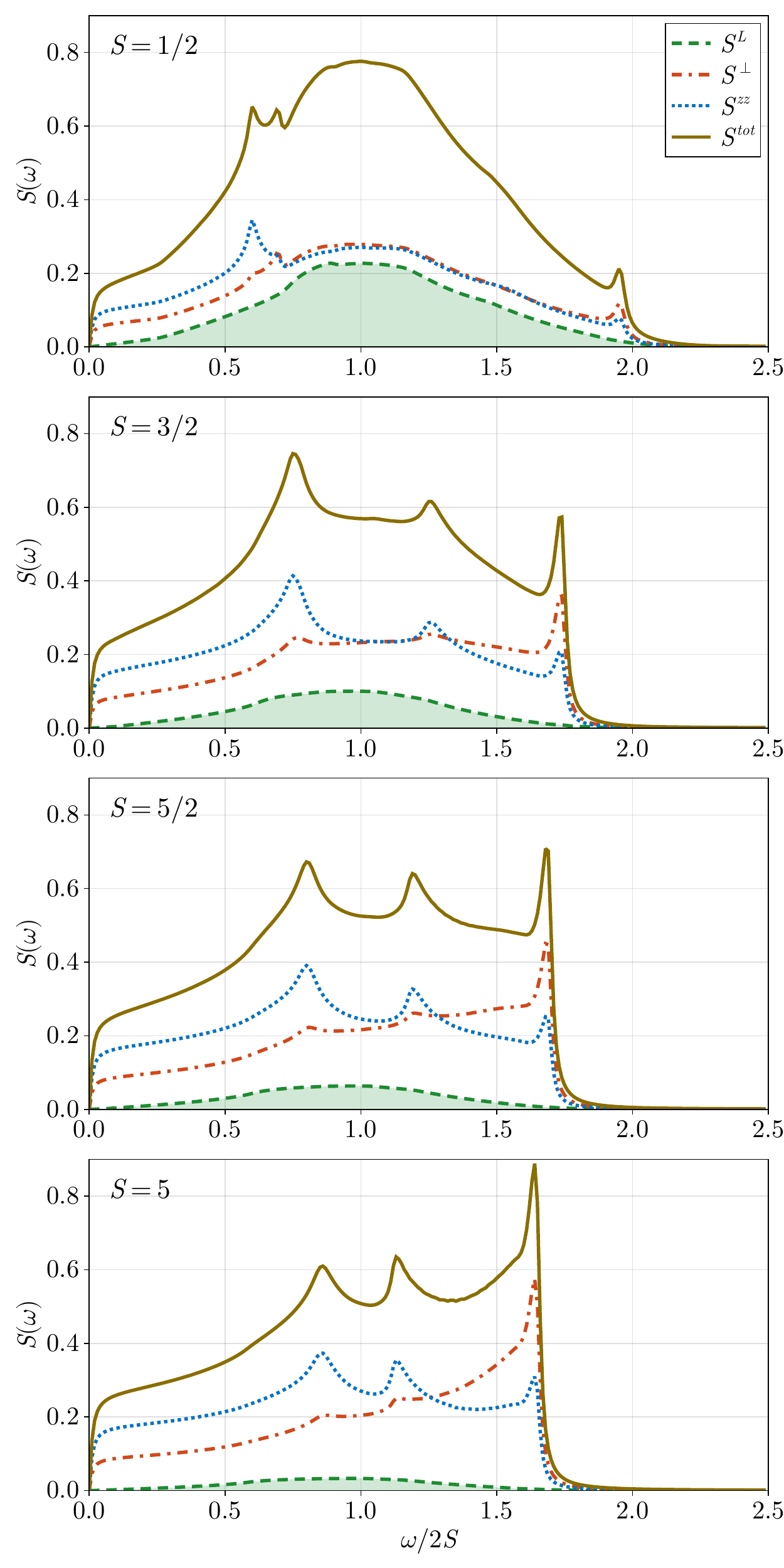}
\caption{Momentum-integrated dynamical structure factor $\S(\omega)$ for $S=1/2$, $3/2$, $5/2$, and $5$. The separate
signals, $\S^{L}$, $\S^{\perp}$, $\S^{zz}$, and $\S^{\mathrm{tot}}$, are drawn with different line styles; the
shading is the area under the pure longitudinal signal $\S^{L}$. The artificial broadening was taken as $\eta/2S=0.01$.}
\label{fig:Sint}
\end{figure}

Figure~\ref{fig:Sint} shows the momentum-integrated structure factor for several spin values $S$. For $S=1/2$ it has a broad maximum near $\omega/2S=1$,
and three sharp peaks associated with van Hove singularities; the one at high energies signaling the upper edge of the spectrum and two at lower energies. The lower-energy ones come from the flat part of the band observed in $\S^{zz}(\Rq,\omega)$ (Fig. \ref{fig:evol}) followed by the $\S^{\perp}(\Rq,\omega)$ (Fig. \ref{fig:decomp}), while near $\omega/2S=2$ the contribution of the two transverse signals is significant.   The decomposition of $\S^{\mathrm{tot}}$ into its contributions shows that at intermediate energies the longitudinal, in-plane transverse, and out-of-plane transverse signals contribute very evenly. This high density of states at
intermediate energies, with less intense peaks than the ones that appear for larger spins, is closely related to the intense spinon continuum that the theory gives in the most quantum case, $S=1/2$. After integrating these densities of states over frequency, we find that the longitudinal signal contributes 24.0\,\% of the total signal.

For $S=3/2$ there are significant changes. The two low energy peaks appear to merge into one, as the high energy peak gains more intensity and a third peak emerges at an intermediate energy scale. These singularities, related to flattened regions of the bands of two-spinon bound states, start to come closer to the expected results for magnon bands, although the two intermediate-energy peaks are related to what happens to the excitations around $M$ and $K/2$ as the spin increases, where the split bands have difficulty collapsing onto the semiclassical magnon. There are still signs of an intense continuum of excitations at intermediate energies. The spectral weight of the longitudinal signal is strongly reduced, contributing only 11.2\,\% of the total signal (see Table \ref{tab:longitudinal_weight}).

As the spin is increased further, to $S=5/2$ or $S=5$, the longitudinal signal keeps losing weight until it becomes almost negligible (7.3\,\% and 3.9\,\% of the total signal, respectively), so that $\S(\omega)$ is essentially transverse. This does not mean that the continuum disappears. In the Schwinger-boson theory spinon pairs contribute to the three components of the spin (Sec.~\ref{sec:model}); in the transverse ones they bind into magnons, but not everywhere in the Brillouin zone: the momentum-resolved spectra of Figs.~\ref{fig:evol}--\ref{fig:cuts} show that even at $S=5$ an appreciable continuum remains in the transverse signals, in particular around $M$ and $K/2$, where the bound state band splits (Sec.~\ref{sec:dos}). The momentum integration mixes this continuum with the density of states of the magnon bands, so $\S(\omega)$ alone does not separate them; it shows a high density of states at intermediate energies, out of which the three peaks mentioned above emerge.

\begin{table}[t]
\centering
\small
\setlength{\tabcolsep}{3pt}
% struts: espacio libre alrededor del contenido de cada fila
\newcommand{\hstrut}{\rule[-1.8ex]{0pt}{4.2ex}}   % fila de S
\newcommand{\fstrut}{\rule[-4.2ex]{0pt}{9ex}}     % fila del cociente
\begin{ruledtabular}
\begin{tabular}{ccccc}
\hstrut $S$ & $1/2$ & $3/2$ & $5/2$ & $5$ \\
\hline
\fstrut $\dfrac{\int_0^\infty d\omega\,\S^{L}(\omega)}{\int_0^\infty d\omega\,\S^{\mathrm{tot}}(\omega)}$ & $24.0\%$ & $11.2\%$ & $7.3\%$ & $3.9\%$
\end{tabular}
\end{ruledtabular}
\caption{Relative spectral weight in the longitudinal channel for the values of the spin $S$ shown in Fig.~\ref{fig:Sint}.}
\label{tab:longitudinal_weight}
\end{table}

The appearance of the two intermediate-energy peaks is characteristic of the Schwinger-boson theory for the isotropic triangular Heisenberg antiferromagnet with $S>1/2$, since a well-defined magnon band, as in LSWT, has at the $M$ point a logarithmic van Hove singularity, at $\omega_M=2SJ$, located halfway between the two peaks. These two peaks are a property of the symplectic-$\mathcal{N}$ decoupling of the isotropic interaction used here, and we show in Sec.~\ref{sec:dos} that the splitting at $M$ disappears for other decouplings of the exchange.

\section{Two-free-spinon density of states and avoided bound-state formation}\label{sec:dos}

The most surprising result of the previous section is that very large spin values are needed to recover the semiclassical limit, in which the Schwinger-boson theory gives the same result as LSWT. This is particularly visible around the $M$ point of the Brillouin zone.  We will now give an explanation for the origin of this phenomenon in our theory. For that purpose, we define the two-free-spinon density of states as
\begin{equation}
  \Dtwo(\Rq,\omega) = \frac1N\sum_{\Rk\sigma\sigma'}
  \delta\big(\omega-\varepsilon^{\sigma}_{\Rk}-\varepsilon^{\sigma'}_{\Rq-\Rk}\big),
  \label{eq:dos}
\end{equation}
where $\varepsilon^{\sigma}_{\Rk}$, $\sigma=\pm$, are the dispersion relations of the free spinons obtained at the saddle-point level. The idea we want to test is the following: the magnon is a bound state of two spinons, and wherever its energy and momentum coincide with those of pairs of free spinons, it can decay into them. The decay rate grows with the number of such pairs available at the magnon energy, so where the density of states (DoS) is high near the point where the magnon pole should emerge, the magnon either becomes short-lived or does not form as a well-defined excitation, and the anomaly arises. This mechanism is distinct from that described by nonlinear spin-wave theory, in which magnons can spontaneously decay into two-magnon states when their dispersion overlaps with the two-magnon continuum, and the decay process is enhanced in regions with a high two-magnon DoS~\cite{Chernyshev2009,Zhitomirsky2013}. Within Schwinger-boson theory, on the other hand, the two-spinon bound state formation is avoided in regions where the two-free-spinon DoS is high. 

\begin{figure}[!htb]
\centering
\includegraphics[width=\columnwidth]{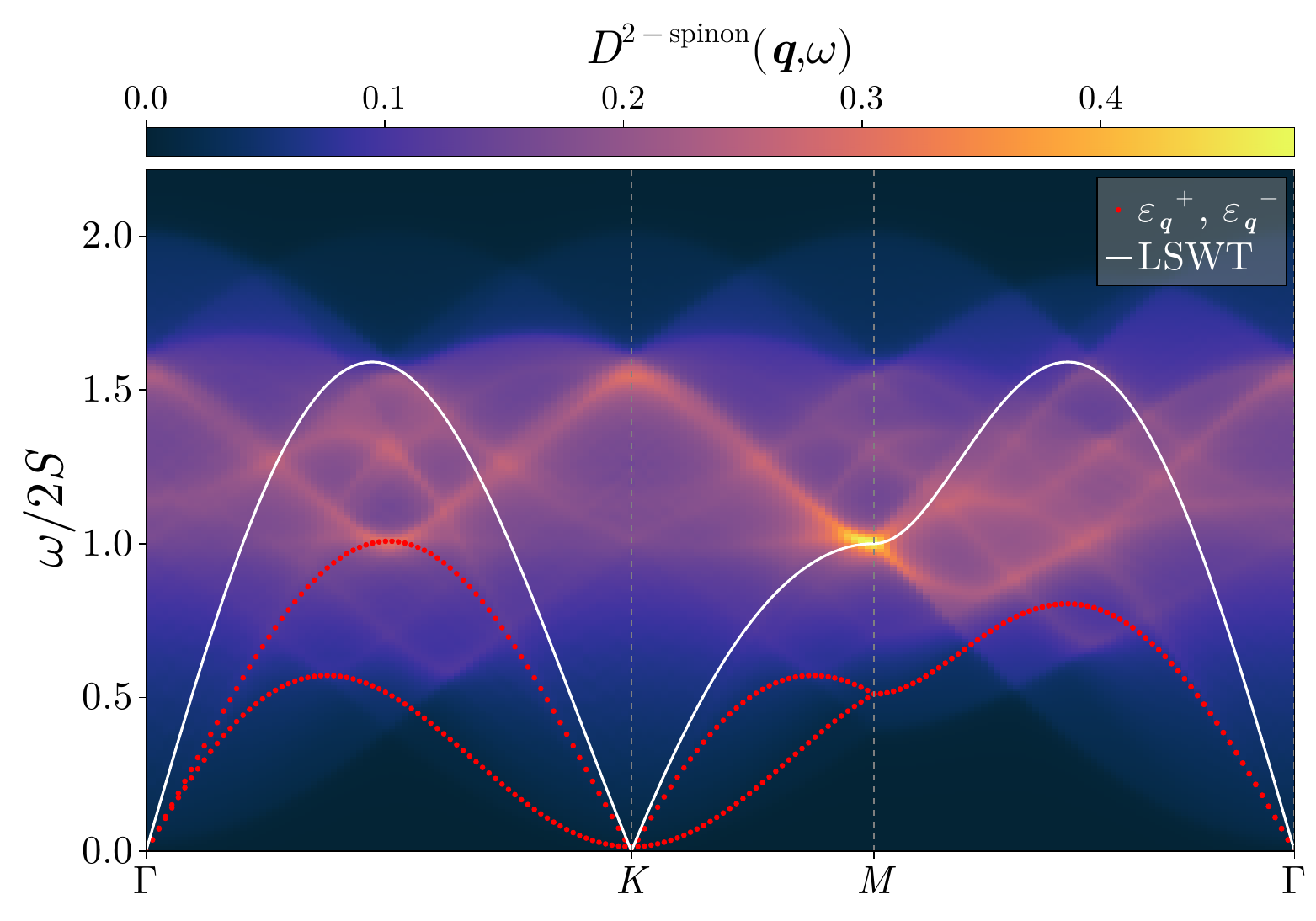}
\caption{False-color plot of the two-free-spinon density of states in the $S=10$ triangular-lattice Heisenberg antiferromagnet. The solid white lines represent the LSWT dispersion relation $\omega_\mathbf{q}$, while the red dots show the mean-field spinon dispersion relations $\varepsilon^{\pm}_{\Rq}$.}
\label{fig:dos}
\end{figure}

Figure~\ref{fig:dos} shows an example in which, for a large spin ($S=10$), there is a sector around the $M$ point of the Brillouin zone where the density of two-free-spinon states is very high for an energy interval. The dispersion of the two-spinon bound states, identified with the magnons, is given by the poles of the RPA matrix~\cite{Ghioldi2018}, and it coincides with the LSWT dispersion in the large-$S$ limit~\cite{Zhang2019}. For large spins, the frequency at which the density of free spinon pairs at $M$ is maximal coincides almost exactly with the frequency of the LSWT magnon, that is, with the energy at which the bound state should form. Since at large $S$ both the saddle-point spinon energies and the magnon energies are proportional to $S$~\cite{Zhang2019}, this coincidence does not disappear as the spin grows. Moreover, the high density of free pairs stays at the energy of the magnon, and what decreases is only the weight of the two-spinon continuum, which vanishes for $S\to\infty$~\cite{Zhang2019}. This is why the classical limit is approached so slowly around $M$.

A large density of two-spinon states at the point where the magnon should form gives an appreciable imaginary part to the pole of the RPA propagator, which produces an almost instantaneous decay of the quasiparticle at that momentum. When a quasiparticle branch enters a two-particle continuum it can break down~\cite{Stone2006,Zhitomirsky2013}, but what usually happens is that the energy levels repel and the band separates from the continuum~\cite{Verresen2019}. Here, however, since the LSWT pole lies above the region of high two-free-spinon DoS on one side of the $M$ point and below it on the other, the level repulsion produces a splitting into two separate bands, and a continuum persists between them.

\begin{figure*}[htb!]
    \centering
    \includegraphics[width=0.85\textwidth]{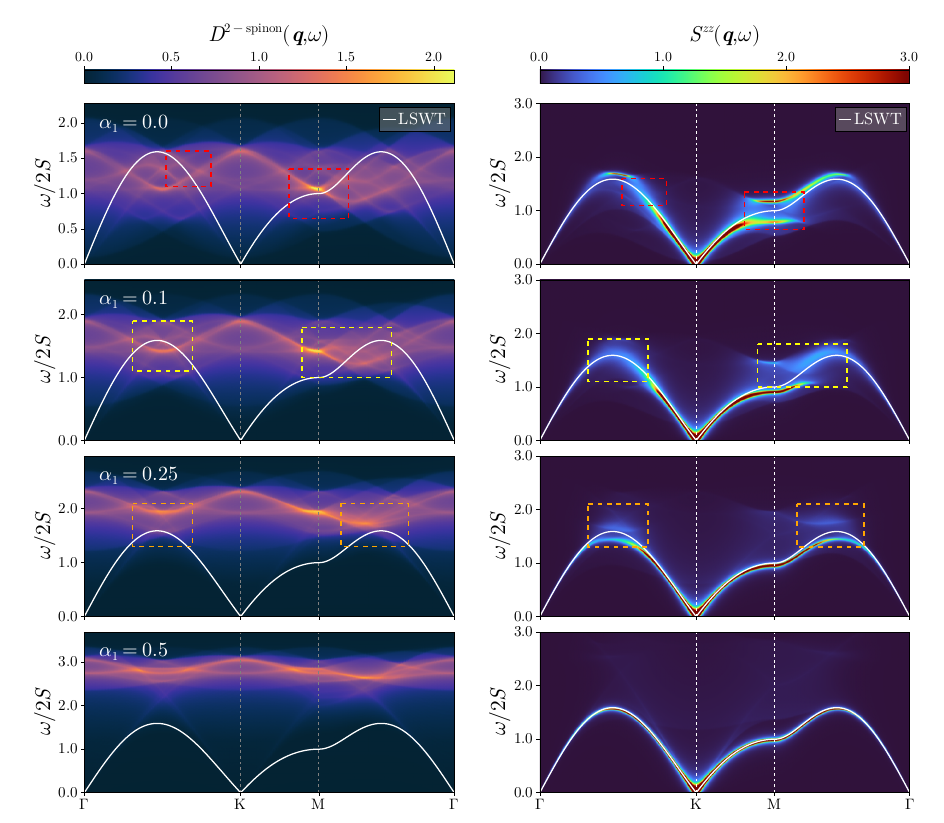}
    \caption{Two-free-spinon density of states $\Dtwo(\Rq,\omega)$ (left column) and $\mathcal{S}^{zz} (\mathbf{q},\omega)$ element of the dynamical spin structure factor  (right column) as a function of the decoupling parameter $\alpha_1$ for spin $S=5/2$. Each row corresponds to the value of $\alpha_1$ indicated in the left panel. The white solid lines represent the LSWT band $\omega_\mathbf{q}$. The dashed rectangles of the same color are a visual aid enclosing the same region of momentum and frequency. The DSSF calculations were performed with a broadening $\eta /2S = 0.01$.}
    \label{fig:dos_vs_stot}
\end{figure*}

At first sight, this prediction may appear unusual, since the magnon bands observed in most triangular antiferromagnets with $S>1$ are believed to be well described by LSWT~\cite{Zhu2026,Shu2023}. On the experimental side, this apparent agreement may partly reflect anisotropy or structural distortions in the materials studied, as well as the finite energy resolution of existing measurements. On the theoretical side, the two-free-spinon DoS is a saddle-point quantity, and the saddle point depends on how the exchange interaction is decoupled, so which decoupling describes a given material has to be decided by comparison with experiment. For K$_2$Ni(SeO$_3$)$_2$~\cite{Kim2026} and K$_2$Mn(SeO$_3$)$_2$ (Sec.~\ref{sec:k2mn}) the decouplings that reproduce the data do not produce the splitting, but this need not be the case for every compound. Higher-resolution inelastic neutron-scattering measurements, together with the growth of higher-quality crystals that more closely approach the isotropic Heisenberg limit, could establish whether this anomaly is realized in some triangular antiferromagnet. We show next that the position of the high-density region depends on the decoupling, whereas the mechanism that hinders the formation of the bound state does not. 

To this end we use the Fierz rearrangement freedom of the Schwinger-boson theory \cite{Jaeckel:2002fierz,Jaeckel2003}, already introduced in the identity of Eq. \eqref{eq:fierz1}, and which has proven effective in describing experiments~\cite{Ghioldi2022,Scheie2024b,Park2024}. Completeness relations on the two-site Hilbert space allow the exchange interaction to be written, without affecting the physical subspace, as
\begin{equation}
  \hat H=J\sum_{\langle ij\rangle}\Bigl[(1-\alpha_1)\nord{\hat B^{\dagger}_{ij}\hat B_{ij}}
  -(1+\alpha_1)\hat A^{\dagger}_{ij}\hat A_{ij}+\alpha_1 S^{2}\Bigr],
  \label{eq:fierzid}
\end{equation}
which assigns a larger or smaller weight to each type of link operator depending on the value of the parameter $\alpha_1$. All the results in the previous sections correspond to $\alpha_1=0$ [Eq.~\eqref{eq:std}]. The form with $\alpha_1=0$ is the symplectic-$\mathcal{N}$, since it is the only large-$\mathcal{N}$ generalization of the isotropic spin interactions that preserves the correct time-reversal properties of the spin~\cite{Flint2009}. No exact result can depend on $\alpha_1$, but within the saddle-point approximation with Gaussian corrections the results are sensitive to it, since the mean-field spinon dispersions are proportional to the modified exchange constants $J(1+\alpha_1)$ and $J(1-\alpha_1)$, and so is the two-free-spinon density of states. The use of the symplectic-$\mathcal{N}$ decoupling scheme, $\alpha_1=0$, should be understood as a heuristic device that guides the choice of auxiliary fields based on a limit in which the theory is controlled. Its validity for the physical case $\mathcal{N}=2$ must be assessed a posteriori, by comparing its results with those of other techniques and with experiments. The dependence on $\alpha_1$ disappears in the classical limit, since the $S\to\infty$ dynamical structure factor with the $1/\mathcal{N}$ correction coincides with the LSWT one for any value of the decoupling parameter~\cite{Zhang2022}. 

Here we will show that, by tuning the decoupling parameter $\alpha_1$, we can shift the density of states and thus form the magnon as a two-spinon bound state in regions where this was previously impossible because of the large number of free spinon pairs available for the magnon to decay into. To this end, we focus on the case $S = 5/2$, a spin value large enough that one usually expects semiclassical behavior well described by LSWT, but for which the usual decoupling $\alpha_1 = 0$ within SBT leads to the decay of the two-spinon bound state in some sectors of the Brillouin zone. We limit the analysis to the $\mathcal{S}^{zz}(\mathbf{q},\omega)$ entry of the DSSF, which is related to the two-free-spinon DoS of Eq. \eqref{eq:dos}.

As shown for $S=10$ in Fig.~\ref{fig:dos}, here we also find for $S=5/2$ that for $\alpha_1=0$ a substantial two-free-spinon DoS is concentrated near the $M$ point and at energies close to the value where the magnon band should form (see the first row of Fig.~\ref{fig:dos_vs_stot}). As the value of $\alpha_1$ is increased continuously from 0 to 1, the two-spinon DoS shifts up in energy and spreads along the entire path in the Brillouin zone. This behavior is shown in the left column of Fig.~\ref{fig:dos_vs_stot}, where we have plotted the two-free-spinon DoS along a high-symmetry path of the Brillouin zone for different values of the decoupling $\alpha_1$. There, it can be seen that, while the decoupling parameter is small, i.e., $\alpha_1 = 0$ or $\alpha_1 = 0.1$, the region of high two-free-spinon density of states overlaps significantly with the LSWT band. 

\begin{figure*}[htb!]
\centering
\includegraphics[width=0.85\textwidth]{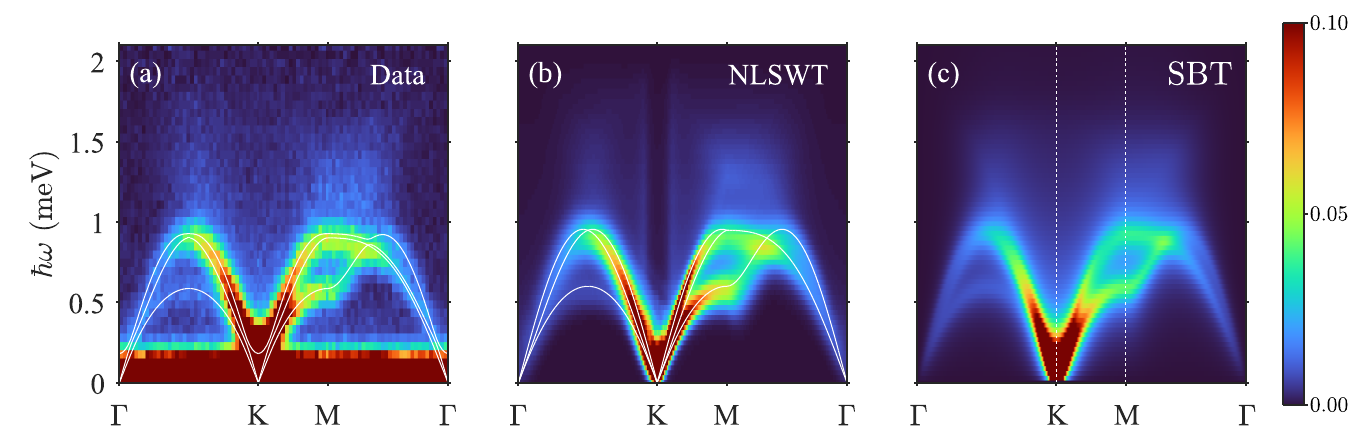}
\caption{(a) Magnetic excitation spectrum of the $S=5/2$ triangular antiferromagnet K$_2$Mn(SeO$_3$)$_2$ measured at $T=0.2$~K and (b) dynamical structure factor from nonlinear spin-wave theory for the TLHAF, both from Ref.~\cite{Zhu2026}. (c) Dynamical structure factor from the Schwinger-boson theory with the parameters of the nonlinear spin-wave fit ($J=0.12$~meV, energy resolution $\Delta E=0.19$~meV, no anisotropy) and the decoupling parameter $\alpha_1=0.43$. Solid white lines in (a) and (b) are the LSWT dispersion relations in the Y phase (with anisotropy) and in the $120^\circ$ phase (without anisotropy), respectively.}
\label{fig:expmap}
\end{figure*}

This overlap between the LSWT band, where the two-spinon bound state should form for a large spin value, and the high two-free-spinon DoS is what produces the decay of the bound state. More precisely, the apparent decay reflects the absence of a well-defined bound state, and the spectrum in this region is characterized by a substantial continuum of weakly bound or nearly free spinons. This is clearly seen in the right column of the first two rows of Fig.~\ref{fig:dos_vs_stot}, which shows the dynamical structure factor for the same decouplings as the left column. Only for $\alpha_1 \geq 0.25$ do the bands become properly defined, although in a certain high-energy region, boxed in the figure, some decay of the bound state into a spinon continuum persists. To help visualize the phenomenon, the first three rows include dashed colored rectangles that correspond to the same energy-momentum region in both the left and right columns (the size of the rectangle changes between rows). Within them, we can discern that three types of phenomena may occur in regions of high two-spinon density of states, some of them simultaneously: (i) avoided bound-state formation and, instead, the existence of a significant spinon continuum; (ii) formation of a bound state with a short lifetime, characterized by an appreciable broadening of the band; and (iii) appearance of other types of collective excitations with a finite lifetime that are not strictly the semiclassical excitations. This last effect can be seen mainly within the right red rectangle for the decoupling $\alpha_1 = 0$, where the semiclassical excitation splits into two bands, one below and one above the energy that the magnon should have.

For decouplings $\alpha_1 \geq 0.5$, Fig.~\ref{fig:dos_vs_stot} also shows that the magnon bands lie entirely away from the sectors with high two-free-spinon density of states, so the Schwinger-boson theory predicts well-defined, long-lived bound states below the spinon continuum, whose dispersion agrees with LSWT. The decoupling $\alpha_1=0.43$ used for K$_2$Mn(SeO$_3$)$_2$ in Sec.~\ref{sec:k2mn} lies between these cases, where the magnon bands are sharp along the whole path, without a splitting at $M$, and only a weak continuum remains above them (Fig.~\ref{fig:descomposicion}).

%============================================================================
\section{Magnetic spectrum of \NoCaseChange{K$_2$Mn(SeO$_3$)$_2$}}\label{sec:k2mn}

\begin{figure*}[htb!]
\centering
\includegraphics[width=\textwidth]{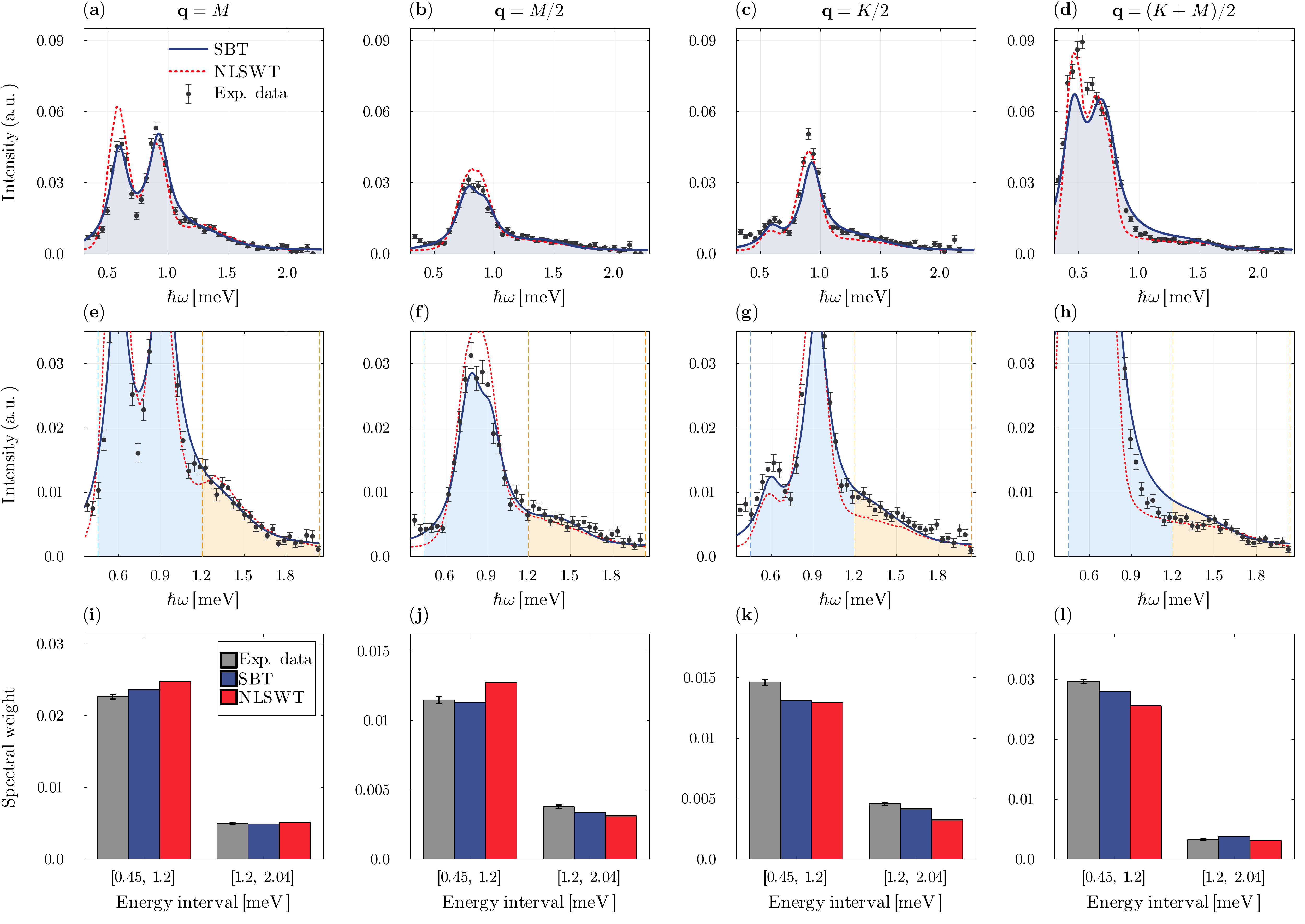}
\caption{Comparison of the Schwinger-boson theory (SBT) prediction (solid blue line) with the nonlinear spin-wave theory (NLSWT) prediction (dashed red line) and the measured neutron intensity (black dots), both from Ref.~\cite{Zhu2026}, for K$_2$Mn(SeO$_3$)$_2$ at four momenta along the high-symmetry path [(a)--(d)]. Energy zoom of the momentum cuts to identify each contribution, the shaded areas show the SBT contribution to the spectral weight in an energy window [(e)--(h)]. Spectral weight contribution to the low-energy interval and high-energy interval at each momentum given by the experimental data (gray bars), the SBT (blue bars), and NLSWT (red bars) [(i)--(l)]. The parameters are the same as the ones used in Fig.~\ref{fig:expmap}. The theoretical spectra were integrated over the experimental resolution, $\pm 0.025~\text{\AA}^{-1}$, rescaled by a global factor to all $\mathbf{q}$, and a constant background of $0.0014$ was added.}
\label{fig:expcuts}
\end{figure*}

As an application to a concrete large-spin antiferromagnet we consider K$_2$Mn(SeO$_3$)$_2$, with effective spin $S=5/2$ on a triangular lattice and close to the Heisenberg limit~\cite{Zhu2026}. It belongs to the selenite family K$_2M$(SeO$_3$)$_2$ ($M=$ Co, Ni, Mn)~\cite{Zhu2025,Kim2026,Zhu2026}, whose $S=1$ member has already been compared with the Schwinger-boson theory~\cite{Kim2026}; K$_2$Mn(SeO$_3$)$_2$ extends that test to large spin.
The magnetism comes from Mn$^{2+}$ ions with $S=5/2$ forming two-dimensional equilateral triangular lattices~\cite{Zhu2026}. The compound is an XXZ antiferromagnet with a weak easy-axis anisotropy that orders magnetically below $T_N=4$~K. The exchange constants coupling the $x$, $y$, and $z$ spin components satisfy $J_{xy}/J_{zz}\simeq0.92$--$0.97$, depending on the method used to estimate them~\cite{Zhu2026}, so the spins order in a plane that contains the $z$ axis, and the anisotropy is small enough for the material to be close to the Heisenberg limit.

Recent inelastic neutron-scattering measurements of this compound reveal bands that are well described by linear spin-wave theory, alongside a substantial continuum of excitations~\cite{Zhu2026}. This coexistence raises questions about the nature of the excitations and the origin of the continuum. As the spin is large and the local magnetization is, in linear spin-wave theory, almost 90\,\% of the classical value, Ref.~\cite{Zhu2026} explained the experiment with nonlinear spin-wave theory (NLSWT), interpreting the high-energy excitations as a two-magnon continuum. Since the experimental energy resolution, $\Delta E = 0.19$~meV, is larger than the estimated nearest-neighbor exchange $J = 0.12$~meV, they used a Heisenberg model without anisotropy, with a $120^\circ$ N\'eel order, arguing that the effects of the anisotropy would not be perceptible in the spectrum at that resolution.

Figures~\ref{fig:expmap}(a) and \ref{fig:expmap}(b) show the measured spectrum and the NLSWT calculation of Ref.~\cite{Zhu2026}, which reproduces the main features of the data. Figure~\ref{fig:expmap}(c) shows the Schwinger-boson result, in which the high-energy excitations form a two-spinon continuum. Our SBT calculation uses the same parameters as the NLSWT one, namely, no anisotropy ($J_{xy}=J_{zz}$), the same exchange constant, and the same energy broadening, with the decoupling parameter $\alpha_1=0.43$ in Eq.~\eqref{eq:fierzid}. This value provides the best agreement with the measured spectrum, while modest variations of $\alpha_1$ have only a minor effect on the calculated results. It can be compared with the decouplings used before to describe the dynamics of other triangular antiferromagnets, $\alpha_1\simeq0.13$ for Ba$_3$CoSb$_2$O$_9$ ($S=1/2$, small easy-plane anisotropy)~\cite{Ghioldi2022} and $0.27$ for K$_2$Ni(SeO$_3$)$_2$ ($S=1$)~\cite{Kim2026}. The three values grow with the spin, although each was fixed with a different criterion (the measured magnon dispersion, the magnon bandwidth of a spin-wave calculation, and here the measured spectrum).  With the existing experimental resolution both theories reproduce the magnon peaks and the overall shape of the continuum, and SBT allows us to interpret the bands as two-spinon bound states and the continuum as quasi-free spinon pairs. A more direct comparison between the two theories and the data is shown in Fig.~\ref{fig:expcuts}, where we can see more clearly the slight discrepancies between them for this case. 

\begin{figure*}[htb!]
\centering
\includegraphics[width=0.95\textwidth]{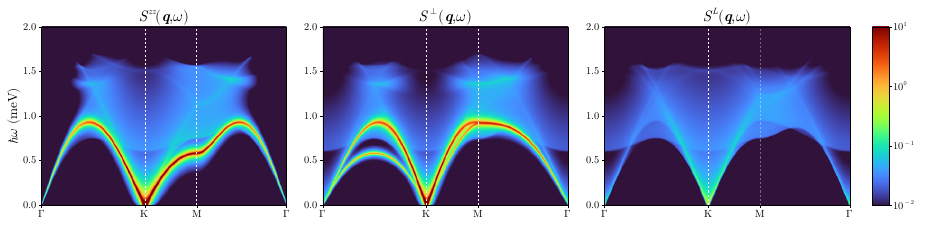}
\caption{Transverse ($\mathcal{S}^{zz}$, $\mathcal{S}^{\perp}$) and longitudinal ($\mathcal{S}^{L}$) contributions to the dynamical spin structure factor shown in Fig.~\ref{fig:expmap}, for $S=5/2$ TLHAF with $\alpha_1 = 0.43 $. The spectra are calculated using an artificial broadening smaller than that used for comparison with the experimental data ($\eta/2S=0.01J$) and a logarithmic scale to resolve the continuum features more clearly.}
\label{fig:descomposicion}
\end{figure*}

To quantify the differences between the two theories and the experimental data, in Fig.~\ref{fig:expcuts}(i)--(l) we integrated the spectral weight at four momenta along the high-symmetry path over two energy intervals, one at lower energies $[0.45,1.2]$~meV  containing the magnon bands and the other at higher energies $[1.2,2.04]$~meV to account for the continuum. In the low energy interval both theories are close to the data at $M/2$ and $K/2$, while the Schwinger-boson theory is closer for $M$ and $(K+M)/2$, although the peaks at this last point appear to be better described by NLSWT. In the high-energy interval the two theories give almost the same weight at the four momenta, except for $K/2$ where NLSWT seems to underestimate the spectral weight. As done in Ref. \cite{Zhu2026}, a constant background of $0.0014$ was added to both theoretical results, and the anisotropic $g$-factors and kinematic form factors were taken into account to fit the intensity data. We also computed the transverse and longitudinal contributions to the dynamical structure factor with the Schwinger-boson theory for a smaller artificial broadening, shown in Fig.~\ref{fig:descomposicion}, and plotted it in a logarithmic scale in order to identify the continuum structure more clearly. We must note that our calculation was performed by taking the magnetic order in the $xy$ plane, since the model is isotropic, the $\mathcal{S}^{zz} (\mathbf{q},\omega)$ is related to out-of-plane excitations, while in the NLSWT calculations of \cite{Zhu2026} the order is taken in the $xz$ plane and the out-of-plane signal is the $\mathcal{S}^{yy} (\mathbf{q},\omega)$. These results show that the longitudinal component is still relevant even at $S=5/2$ for this compound, and after integrating it over momentum and frequency, we find that it represents $5.8$~\% of the total spectral weight \footnote{For this estimate, we took the intensity to be the trace of the DSSF, so that the mixed contribution vanishes in the calculation.}, given that the most prominent contribution to the continuum away from the Goldstone mode comes from the transverse signals.

A higher resolution in the data will also require including the XXZ anisotropy in the model. In nonlinear spin-wave theory this is nontrivial~\cite{Mauri2026}, and the nonlinear corrections have divergences that must be regularized carefully~\cite{Chernyshev2009}, while in the Schwinger-boson theory, where the $1/\mathcal{N}$ corrections follow from a well-defined diagrammatic expansion~\cite{Zhang2022}, it has not yet been done for the Y-phase ground state of the easy-axis model.

The same comparison was made for the $S=1$ compound K$_2$Ni(SeO$_3$)$_2$~\cite{Kim2026}, where neither theory alone describes the whole continuum: the Schwinger-boson theory reproduces its onset just above the magnon bands and spin-wave theory its upper edge, and both theories place the continuum in different channels, mostly transverse in the former and mostly longitudinal in the latter. The present results show a more subtle pattern for $S=5/2$. Despite quantitative differences in some of the spectral peaks, both theories describe the magnon modes reasonably well, while the continuum, although its spectral weight is correctly accounted for, shows slight differences in structure between the two approaches. At higher energies, the Schwinger-boson theory is closer to the measured weight at three of the four momenta of Fig.~\ref{fig:expcuts} and as close as NLSWT at the fourth, and its continuum is mostly transverse (Fig.~\ref{fig:descomposicion}). In any case, the $1/\mathcal{N}$-corrected Schwinger-boson theory reproduces the magnon modes of the two nearly isotropic compounds studied so far, with $S=1$ and $S=5/2$. Whether the continuum originates from magnon or spinon pairs remains an open question, which a finer comparison between the two approaches and higher-resolution measurements should be able to answer.

%============================================================================
\section{Conclusions}\label{sec:conc}

We have studied the excitation spectrum of the spin-$S$ triangular-lattice Heisenberg antiferromagnet with the Schwinger-boson theory including $1/\mathcal{N}$ corrections, separating the in-plane dynamical structure factor into longitudinal, transverse, and mixed contributions through the relation between the local and the laboratory reference frames. The longitudinal response is an incoherent continuum at all $S$, with no peaks, and its share of the momentum-integrated weight decreases from 24\,\% at $S=1/2$ to 3.9\,\% at $S=5$. The transverse bands of two-spinon bound states converge to LSWT as $S$ grows, except near the $M$ and $K/2$ points where, with the decoupling $\alpha_1=0$, the magnon splits into two branches whose separation decreases slowly with $S$ and is still visible at $S=50$. We also computed the momentum-integrated structure factor for different spin values. Upon integration, the mixed terms vanish and the longitudinal and transverse channels decouple, and the splitting anomaly manifests itself as two peaks. The two-free-spinon density of states traces the splitting to the overlap of the nominal magnon branch with a region of high density of two-free-spinon states. This region can be shifted by exploiting the Fierz rearrangement freedom of the Schwinger-boson theory, that is, by changing the mean-field decoupling parameter of the isotropic exchange interaction written in terms of the bosons, which allows the bound state to form where it previously could not. Setting the decoupling parameter $\alpha_1=0.43$ the theory describes the inelastic neutron scattering spectrum of the $S=5/2$ triangular antiferromagnet K$_2$Mn(SeO$_3$)$_2$ as well as NLSWT, both capturing the magnon peaks and the continuum with slight differences. Together with the case of K$_2$Ni(SeO$_3$)$_2$~\cite{Kim2026}, this shows that the theory describes the two nearly isotropic triangular antiferromagnets with $S>1/2$ studied so far.

Remarkably, Schwinger-boson theory, originally regarded as suited mainly to disordered states such as quantum spin liquids, not only accurately captures the spin dynamics of ordered frustrated antiferromagnets when quantum fluctuations are strong~\cite{Ghioldi2022,Scheie2024b,Kim2026}, but also connects to the semiclassical regime, correctly accounting for intermediate spin values. Throughout this range, from $S=1/2$ to large $S$, the theory describes the magnons as two-spinon bound states and the continuum as quasi-free spinon pairs, with a longitudinal weight that decreases gradually with $S$. The excitation continua observed in large-spin triangular-lattice antiferromagnets are thus compatible with both magnon and spinon descriptions. A more detailed comparison between the two theories, together with higher-resolution experiments capable of resolving the structure of the continuum, will be needed to settle the nature of these excitations.

\section*{Acknowledgments}
We thank Mengze Zhu for providing the data from Ref.~\cite{Zhu2026} used in Fig.~\ref{fig:expcuts} and L. M. Chinellato for insightful discussions. Part of the results presented in this work have been obtained by using the facilities of the CCT-Rosario Computational Center, member of the High Performance Computing National System (SNCAD, SICyT - Argentina).

\bibliography{references}

\end{document}